\pdfoutput=1
\documentclass[11pt,a4paper]{amsart}

\usepackage[T1]{fontenc}
\usepackage[english]{babel}
\usepackage{mlmodern}
\usepackage{microtype}

\usepackage{mathtools}
\usepackage{amssymb}

\newcommand{\jt}{\mathbin{\rightarrow}}
\newcommand{\n}{\neg}
\newcommand{\et}{\mathbin{\wedge}}
\newcommand{\B}{\Box}
\newcommand{\D}{\Diamond}
\newcommand{\mt}[1]{\mathtt{#1}}

\newcommand{\vp}{\varphi}
\newcommand{\ov}[1]{\overline{#1}}
\usepackage{enumitem}
\usepackage{booktabs}
\usepackage{array}
\usepackage{tikz}
\usetikzlibrary{arrows.meta,positioning}
\newcolumntype{?}{!{\vrule width 1.6pt}}

\setlist[enumerate,1]{label=(\roman*)}

\usepackage[dvipsnames,svgnames,x11names]{xcolor}
\usepackage[normalem]{ulem}

\newif\ifworkingdraft
\workingdraftfalse

\ifworkingdraft
  \usepackage[
    colorinlistoftodos,
    prependcaption,
    textsize=footnotesize
  ]{todonotes}
  \newcommand{\question}[2][]{%
    \todo[linecolor=Orange,backgroundcolor=Yellow!30,
      bordercolor=Orange,#1]{[Q] #2}%
  }
  \newcommand{\important}[2][]{%
    \todo[linecolor=Red!70!black,backgroundcolor=Red!20,
      bordercolor=Red!70!black,size=\normalsize,#1]{\textbf{!} #2}%
  }
\else
  \usepackage[disable]{todonotes}
  \newcommand{\question}[2][]{}
  \newcommand{\important}[2][]{}
\fi

\usepackage{zref-clever}
\usepackage[hidelinks,pdfusetitle]{hyperref}
\zcsetup{nameinlink = true, abbrev = false, cap = true}

\theoremstyle{plain}
\newtheorem{theorem}{Theorem}[section]
\newtheorem{lemma}[theorem]{Lemma}
\newtheorem{fact}[theorem]{Fact}
\newtheorem{proposition}[theorem]{Proposition}

\theoremstyle{definition}
\newtheorem{definition}[theorem]{Definition}
\newtheorem{example}[theorem]{Example}

\theoremstyle{remark}

\zcRefTypeSetup{fact}{
  Name-sg = Fact, name-sg = fact, Name-pl = Facts, name-pl = facts
}
\AddToHook{env/theorem/begin}{\zcsetup{countertype={theorem=theorem}}}
\AddToHook{env/lemma/begin}{\zcsetup{countertype={theorem=lemma}}}
\AddToHook{env/fact/begin}{\zcsetup{countertype={theorem=fact}}}
\AddToHook{env/proposition/begin}{\zcsetup{countertype={theorem=proposition}}}
\AddToHook{env/definition/begin}{\zcsetup{countertype={theorem=definition}}}
\AddToHook{env/example/begin}{\zcsetup{countertype={theorem=example}}}
\AddToHook{env/remark/begin}{\zcsetup{countertype={theorem=remark}}}

\newcommand{\K}{\textbf{K}}
\newcommand{\VK}{\vDash_{\K}}   
\newcommand{\T}{\top}
\newcommand{\Bot}{\bot}
\newcommand{\AM}{A_M}               
\newcommand{\Gd}{\Gamma}            

\newcommand{\eqP}{\approx_P}
\newcommand{\emp}{\mt{e}}  
\newcommand{\Prop}{\mt{Prop}}
\newcommand{\Fm}{\mt{Form}}
\newcommand{\meta}{\ensuremath{\Rightarrow}}
\newcommand{\Rmeta}{\ensuremath{\Leftarrow}}

\title[Unification for modal logic \textbf{K} is undecidable]{Unification for modal logic \textbf{K} is undecidable.\\ A short note}

\author{Pawel Pawlowski}
\address{CLPS, Ghent University, Belgium}
\thanks{Pawel Pawlowski acknowledges funding from the Research Foundation--Flanders (FWO) under grant no.~1255724N}

\keywords{modal logic, unification, undecidability, word problem}
\date{\today}

\begin{document}

\begin{abstract}
We show that unification in the modal logic \K{} is undecidable.
On 9.09.2026 we started working on the problem of decidability of unification. After long hours of back and forth, using a custom harness and browser interactions, we arrived at the proof on 29.11.2026. Here we present a short note with an accompanying Lean formalization. It is not the original proof that the LLMs managed to construct. The original proof was very convoluted and not easy for us to read. Here we present a simplification, which we obtained in a dialogue with the models. Later we plan to develop a full paper, since we also obtained more results in the vicinity of this problem, which still need to be properly checked.
\end{abstract}

\maketitle

\section{Introduction}

A unifier of a formula $\vp$ in a logic \textbf{L} is a substitution that turns $\vp$ into a theorem of \textbf{L}, and the unification problem for \textbf{L} asks whether a given formula has a unifier. The notion comes from automated reasoning \cite{BaaderSnyder2001}. For modal and intermediate logics it was developed by Ghilardi \cite{Ghilardi1999,Ghilardi2000} and Rybakov \cite{Rybakov1997}, and surveys can be found in \cite{BaaderGhilardi2011,Balbiani2019}. In description logics, unification of concept terms was introduced, for the description logic $\mathcal{FL}_0$, to detect redundancies in knowledge bases \cite{BaaderNarendran2001}, and \K{} is a notational variant of the description logic $\mathcal{ALC}$ with one role.

For many transitive modal logics, among them \textbf{K4}, \textbf{S4} and \textbf{GL}, unification is decidable \cite{Ghilardi2000,Rybakov1997}. For \K{} itself the question has stayed open. Wolter and Zakharyaschev showed that unification becomes undecidable once \K{} is extended with the universal modality, and they called the case of \K{} one of the major open problems in modal and description logic \cite{WolterZakharyaschev2008}. Je\v{r}\'abek showed that \K{} has nullary unification type \cite{Jerabek2015}.

In this note we show that unification in \K{} is undecidable, already for formulas in one variable. We reduce to it the word problem for finitely presented monoids, which is undecidable by a classical theorem of Markov and Post \cite{Markov1947,Post1947}. \zcref[S]{sec:prelim} fixes the notation, and \zcref{sec:proof} contains the reduction.

\section{Preliminaries}\label{sec:prelim}

Formulas are built from a countably infinite set $\Prop=\{p_0,p_1,\ldots\}$ of variables, the constants $\T$ and $\Bot$, the connectives $\et$, $\lor$ and $\jt$, and the operator $\B$. We write $\Fm$ for the set of formulas and $p$ for $p_0$. As usual, $\n\vp:=\vp\jt\Bot$, $\D\vp:=\n\B\n\vp$ and $\vp\leftrightarrow\psi:=(\vp\jt\psi)\et(\psi\jt\vp)$, and $\B^n\vp$ and $\D^n\vp$ denote $\vp$ preceded by $n$ boxes or $n$ diamonds. An empty conjunction is $\T$, and an empty disjunction is $\Bot$. A formula is \textbf{ground} iff it contains no variable. A \textbf{substitution} is a map $\sigma:\Prop\to\Fm$, extended to formulas by simultaneous replacement. For formulas $A(p)$ and $\psi$, we write $A(\psi)$ for the result of replacing every occurrence of $p$ in $A(p)$ by $\psi$.

A \textbf{Kripke frame} is a pair $\langle W,R\rangle$ of a non-empty set $W$ and a relation $R\subseteq W\times W$, and a \textbf{Kripke model} adds a valuation $V:\Prop\to\mathcal P(W)$. A \textbf{path} of length $n$ from $x$ is a sequence $x=x_0,\ldots,x_n$ with $x_iRx_{i+1}$ for every $i<n$, and we write $xR^ny$ iff there is such a path with $x_n=y$. Truth $x\models\vp$ is defined as usual, with $x\models\B\vp$ iff $y\models\vp$ for every $y$ with $xRy$. The truth value of a ground formula does not depend on the valuation. A formula is \textbf{valid} in a frame iff it is true at every world under every valuation, \K{} is the set of formulas valid in every Kripke frame, and we write $\VK\vp$ for $\vp\in\K$.

\begin{fact}[Substitution]\label{fact:subst}
Let $\langle W,R,V\rangle$ be a Kripke model and $\sigma$ a substitution, and put $V^\sigma(p_i):=\{y\in W:y\models\sigma(p_i)\}$. Then for every formula $\vp$ and every $x\in W$, $x\models\sigma(\vp)$ in $\langle W,R,V\rangle$ iff $x\models\vp$ in $\langle W,R,V^\sigma\rangle$.
\end{fact}

In particular, \K{} is closed under substitution.

\begin{definition}[Unification]\label{def:unification}
A \textbf{unifier} of a formula $\vp$ is a substitution $\sigma$ with $\VK\sigma(\vp)$, and $\vp$ is \textbf{unifiable} iff it has a unifier. The \textbf{unification problem} for \K{} asks, given a formula $\vp$, whether $\vp$ is unifiable.
\end{definition}

A \textbf{monoid} is a set with an associative binary operation and an identity element. For a finite alphabet $\Sigma$, the \textbf{free monoid} over $\Sigma$ is the set $\Sigma^*$ of words over $\Sigma$ with concatenation and the empty word $\emp$. A \textbf{congruence} on a monoid is an equivalence relation $\approx$ such that $xy\approx x'y'$ whenever $x\approx x'$ and $y\approx y'$. The quotient by $\approx$ is the monoid of the classes $\ov{x}$ with $\ov{x}\,\ov{y}:=\ov{xy}$.

\begin{definition}[Presentations]\label{def:presentation}
A \textbf{presentation} $\langle\Sigma\mid P\rangle$ consists of a finite alphabet $\Sigma$ and a set $P\subseteq\Sigma^*\times\Sigma^*$ of \textbf{defining relations}, written $r=s$. The relation $\eqP$ is the least congruence on $\Sigma^*$ that contains $P$, and the monoid \textbf{presented} by $\langle\Sigma\mid P\rangle$ is $\Sigma^*/{\eqP}$. The presentation is \textbf{finite} iff $P$ is finite. Its \textbf{word problem} asks, given $u,v\in\Sigma^*$, whether $u\eqP v$.
\end{definition}

A \textbf{step} passes from a word $\alpha r\gamma$ to $\alpha s\gamma$, or from $\alpha s\gamma$ to $\alpha r\gamma$, where $(r,s)\in P$ and $\alpha,\gamma\in\Sigma^*$.

\begin{fact}\label{fact:steps}
For all $u,v\in\Sigma^*$, $u\eqP v$ iff $u$ can be transformed into $v$ by finitely many steps.
\end{fact}

\begin{theorem}[Markov, Post]\label{thm:markovpost}
There is a finite presentation whose word problem is undecidable \cite{Markov1947,Post1947}.
\end{theorem}

We use only the existence of such a presentation, and this is what our Lean verification proves.\footnote{The verification derives it from the undecidability of the halting problem, in the style of the Polish-American logician Emil Post \cite{Post1947}.} A much smaller presentation was given by Tseytin \cite{Tseytin1958}.

\begin{example}\label{ex:nice}
Let $\Sigma=\{a,b\}$ and $P=\{ab=a,\ ba=b\}$. We call $\langle\Sigma\mid P\rangle$ the \emph{nice presentation} and use it as our running example.\footnote{We call it nice because we believe it is a good illustrative example.} Both sides of each relation are non-empty and begin with the same letter, so steps preserve non-emptiness and the first letter. Conversely, every non-empty word is equivalent to its first letter, e.g.\ $aa\eqP aba\eqP ab\eqP a$. Hence the presented monoid has three elements, $\ov{\emp}=\{\emp\}$, $\ov{a}=a\Sigma^*$ and $\ov{b}=b\Sigma^*$.
\end{example}

\section{The reduction}\label{sec:proof}

Fix a finite presentation $\langle\Sigma\mid P\rangle$ with $\Sigma=\{a_1,\ldots,a_k\}$, and let $M$ be the monoid it presents. For words $u,v$ we define a formula $\Phi_{u,v}$ in the single variable $p$ such that $u\eqP v$ iff $\Phi_{u,v}$ is unifiable (\zcref{prop:reduction}). Together with \zcref{thm:markovpost} this gives the main result (\zcref{thm:main}).

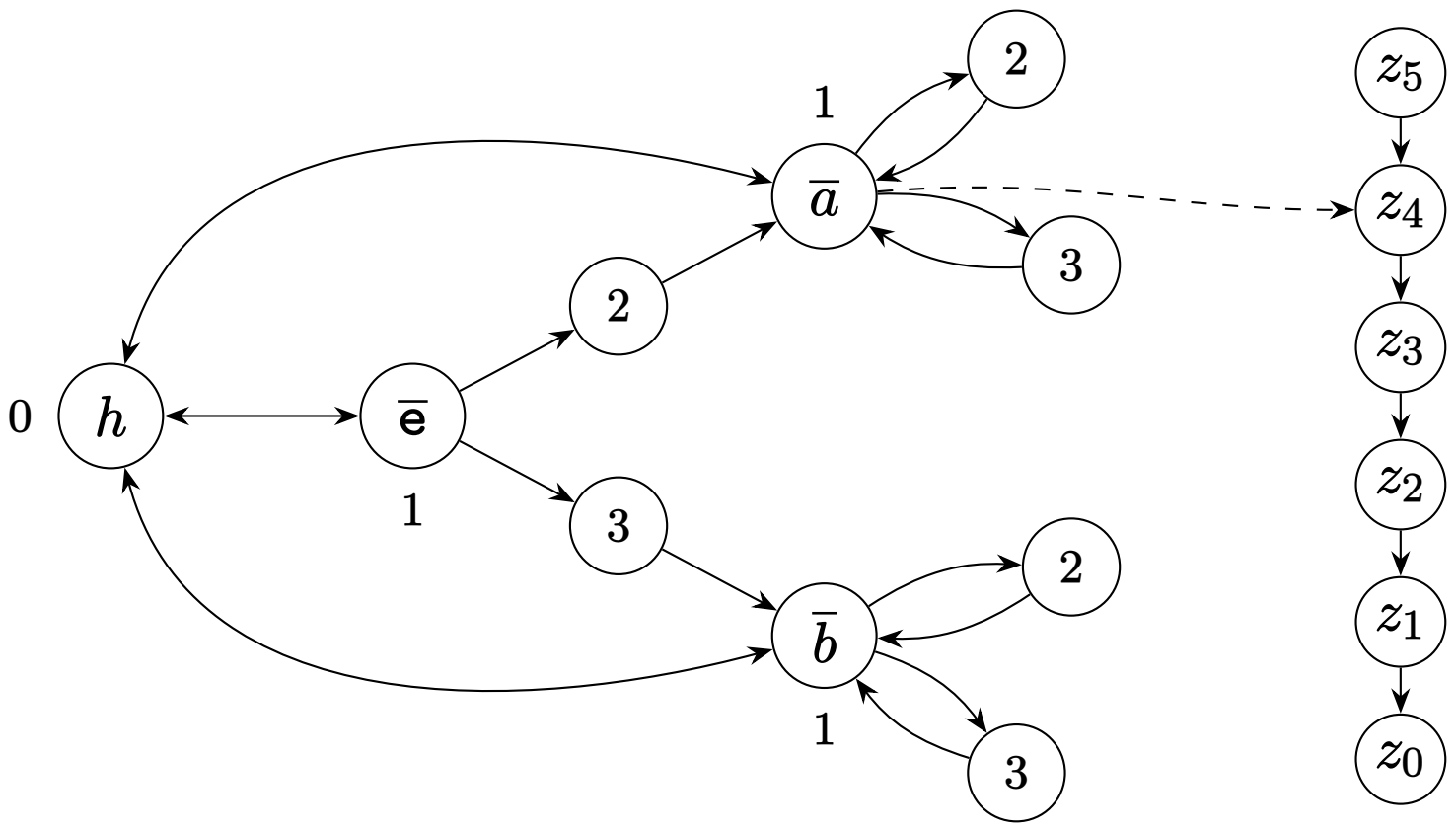
\begin{figure}[ht]
\centering
\begin{tikzpicture}[scale=0.92,>=Stealth,w/.style={circle,draw,minimum size=7mm,inner sep=0pt},m/.style={circle,draw,minimum size=6.5mm,inner sep=0pt,font=\footnotesize},lab/.style={font=\footnotesize}]
\node[w] (h) at (-1.6,0) {$h$};
\node[w] (E) at (0.6,0) {$\ov{\emp}$};
\node[w] (A) at (3.6,1.6) {$\ov{a}$};
\node[w] (B) at (3.6,-1.6) {$\ov{b}$};
\node[m] (cEa) at (2.1,0.8) {$2$};
\node[m] (cEb) at (2.1,-0.8) {$3$};
\node[m] (cAa) at (5.0,2.6) {$2$};
\node[m] (cAb) at (5.4,1.1) {$3$};
\node[m] (cBa) at (5.4,-1.1) {$2$};
\node[m] (cBb) at (5.0,-2.6) {$3$};
\draw[->] (E) -- (cEa); \draw[->] (cEa) -- (A);
\draw[->] (E) -- (cEb); \draw[->] (cEb) -- (B);
\foreach \x/\c in {A/cAa,A/cAb,B/cBa,B/cBb}{\draw[->] (\x) to[bend left=18] (\c); \draw[->] (\c) to[bend left=18] (\x);}
\draw[<->] (h) -- (E);
\draw[<->] (h) to[out=75,in=165] (A);
\draw[<->] (h) to[out=-75,in=-165] (B);
\foreach \i in {0,...,5}{\node[w,minimum size=6mm] (z\i) at (7.8,-2.5+\i) {$z_{\i}$};}
\foreach \i [evaluate=\i as \j using int(\i-1)] in {1,...,5}{\draw[->] (z\i) -- (z\j);}
\node[lab,left=1pt of h] {$0$};
\node[lab,below=1pt of E] {$1$};
\node[lab,above=1pt of A] {$1$};
\node[lab,below=1pt of B] {$1$};
\draw[->,dashed] (A) to[out=5,in=180] (z4);
\end{tikzpicture}
\caption{The frame $\langle M^*,R^*\rangle$ for the nice presentation, $u=ab$ and $v=ba$. A world marked with $j$ also sees $z_j$, and every world other than the $z_i$ sees $z_5$, but these arrows are not drawn.}\label{fig:countermodel}
\end{figure}

We first explain the idea. Consider the Kripke frame $\langle M,R\rangle$ in which $xRy$ iff $y=x\ov{a}$ for some $a\in\Sigma$. The path for a word $w$ is the sequence of the classes of the prefixes of $w$, from $\ov{\emp}$ to $\ov{w}$, so $u\eqP v$ iff the paths for $u$ and for $v$ end at the same world. In the nice presentation $R$ consists of $(\ov{\emp},\ov{a})$, $(\ov{\emp},\ov{b})$, $(\ov{a},\ov{a})$ and $(\ov{b},\ov{b})$, and the paths for $ab$ and $ba$ end at $\ov{a}$ and $\ov{b}$. \emph{Prima facie} it would suffice to have a box $[a]$ for each letter $a$, following only the arrows $xR\,x\ov{a}$, and a formula $\chi$ true exactly at $\ov{u}$. Then a defining relation $r=s$ would be expressed by $[r]p\leftrightarrow[s]p$, the equation $u=v$ by $[u]\chi\leftrightarrow[v]\chi$, and the question whether $u\eqP v$, in a first approximation, by
\[
\textstyle\bigwedge_{(r,s)\in P}([r]p\leftrightarrow[s]p)\jt([u]\chi\leftrightarrow[v]\chi).
\]
Since a unifier may replace every variable, the boxes $[a]$ and the formula $\chi$ must be built from ground formulas, and these depend only on the frame. The upshot is that the worlds to be told apart must differ in the frame itself. We replace each arrow $xR\,x\ov{a}$ by a detour through a new world $c(x,a)$, which records the letter $a$. We attach a path $z_m,\ldots,z_0$ ending in a world without successors, so that ground formulas can measure the length of paths, and we mark each kind of world by the point of this path it sees. Finally, a world $h$ that sees all elements lets one formula speak about all elements at once. The resulting frame is given in \zcref{def:altered} and shown in \zcref{fig:countermodel}.

Let $m:=k+3$, let $L$ be the maximal length of a word occurring in $P$, or $L:=0$ if $P$ is empty, and let $d:=\max(3,2L+1)$. For the nice presentation $a_1=a$, $a_2=b$, $k=2$, $m=5$, $L=2$ and $d=5$.

\begin{definition}[Auxiliary formulas]\label{def:ground}
For every $j\in\mathbb N$ let $\beta_j:=\D^j\T\et\n\D^{j+1}\T$ and $\mu_j:=\D^{m+1}\T\et\D\beta_j\et\bigwedge_{i<j}\n\D\beta_i$, and let $\delta:=\mu_1\et\D\mu_0$. For a formula $\lambda$ and a word $w=a_{i_1}\cdots a_{i_q}$ let
\[
[w]\lambda:=\B(\mu_{i_1+1}\jt\B(\delta\jt\B(\mu_{i_2+1}\jt\B(\delta\jt\cdots\B(\mu_{i_q+1}\jt\B(\delta\jt \lambda))\cdots)))),
\]
and $[\emp]\lambda:=\lambda$.
\end{definition}

In every Kripke model, $x\models\beta_j$ iff the longest path from $x$ has length $j$. So we measure the distance via the length of a path, and we force the path by iterations of modal operators. Further, $x\models\mu_j$ iff there is a path of length $m+1$ from $x$, $x$ sees a world satisfying $\beta_j$, and $x$ sees no world satisfying $\beta_i$ for $i<j$. If $i<j$, then $\mu_j$ contains $\n\D\beta_i$ while $\mu_i$ contains $\D\beta_i$, so no two of the formulas $\mu_j$ are true at the same world. In particular $\VK\delta\jt(\n\mu_0\et\D\mu_0)$. Moreover, $x\models[a_i]\lambda$ iff $y\models\lambda$ for all $z,y$ with $xRz$, $z\models\mu_{i+1}$, $zRy$ and $y\models\delta$, and $[uv]\lambda=[u][v]\lambda$. In the nice presentation $[a]\lambda=\B(\mu_2\jt\B(\delta\jt\lambda))$ and $[b]\lambda=\B(\mu_3\jt\B(\delta\jt\lambda))$.

\begin{definition}[The translation]\label{def:formulas}
For words $u,v$ let
\begin{align*}
\AM(p)&:=\bigwedge_{(r,s)\in P}\B(\delta\jt ([r]p\leftrightarrow[s]p))\et\bigwedge_{a\in\Sigma}\bigl(\B(\delta\jt p)\jt\B(\delta\jt [a]p)\bigr),\\
\Gd(p)&:=\mu_0\et\bigwedge_{l=1}^{2d+2}\bigl((p\jt\B^l(\mu_0\jt p))\et(\n p\jt\B^l(\mu_0\jt\n p))\bigr),\\
D_{u,v}&:=\B(\delta\jt ([u]\D\beta_{k+2}\leftrightarrow[v]\D\beta_{k+2})),\\
\Phi_{u,v}&:=(\Gd(p)\et\AM(p))\jt D_{u,v}.
\end{align*}
\end{definition}

So $\Phi_{u,v}$ is the first approximation made precise, with $\chi=\D\beta_{k+2}$. The first part of $\AM(p)$ requires $[r]p$ and $[s]p$ to have the same truth value at every successor satisfying $\delta$, for each $(r,s)\in P$, and the second part lets the relations act inside words (\zcref{lem:instances}). The formula $\Gd(p)$ is needed only in \zcref{lem:compression}. Given $u$ and $v$, the formula $\Phi_{u,v}$ can clearly be computed. In the nice presentation $\AM(p)$ is the conjunction of $\B(\delta\jt([a][b]p\leftrightarrow[a]p))$, $\B(\delta\jt([b][a]p\leftrightarrow[b]p))$, $\B(\delta\jt p)\jt\B(\delta\jt[a]p)$ and $\B(\delta\jt p)\jt\B(\delta\jt[b]p)$, and $D_{ab,ba}=\B(\delta\jt([a][b]\D\beta_4\leftrightarrow[b][a]\D\beta_4))$.

We now show that $\Phi_{u,v}$ is not unifiable if $u\not\eqP v$. The key observation is that, by \zcref{fact:subst}, every formula $\sigma(p)$ acts in a fixed frame as a valuation of $p$. So one frame suffices.\footnote{The frame may have to be infinite. For $\langle a,b\mid ab=\emp\rangle$, refuting $\Phi_{ba,\emp}$ at a fixed world under every valuation in a finite frame would induce a finite monoid of relations with $ab=\emp$ but $ba\neq\emp$. The finite model property of $K$ applies to individual substitution instances.}

\begin{definition}[The frame for $u$]\label{def:altered}
Let $M^*:=M\cup\{c(x,a):x\in M,\ a\in\Sigma\}\cup\{z_0,\ldots,z_m\}\cup\{h\}$, where the $c(x,a)$, the $z_j$ and $h$ are new and pairwise distinct. The relation $R^*\subseteq M^*\times M^*$ consists of the following pairs.
\begin{enumerate}
\item $xR^*c(x,a)$ and $c(x,a)R^*x\ov{a}$ for every $x\in M$ and $a\in\Sigma$.
\item $z_{j+1}R^*z_j$ for every $j<m$.
\item $hR^*x$ and $xR^*h$ for every $x\in M$.
\item $hR^*z_0$, $xR^*z_1$ for every $x\in M$, $c(x,a_i)R^*z_{i+1}$ for every $x\in M$ and $1\leq i\leq k$, $\ov{u}R^*z_{k+2}$, and $wR^*z_m$ for every $w\in M^*\setminus\{z_0,\ldots,z_m\}$.
\end{enumerate}
\end{definition}

Clause (i) replaces each move by a detour through a new world recording its letter, so no two elements of $M$ are related by $R^*$. By clause (iv), $h$ sees $z_0$, every element sees $z_1$, every world $c(x,a_i)$ sees $z_{i+1}$, and $\ov{u}$ also sees $z_{k+2}$. Every world outside the path also sees $z_m$.\footnote{We need $m>k+2$, since otherwise $z_m$ would be one of the worlds $z_0,\ldots,z_{k+2}$ used for marking, and it would be seen by every world outside the path. For instance, with $m=k+2$ every element would satisfy $\D\beta_{k+2}$.}

\begin{lemma}[Countermodel]\label{lem:countermodel}
If $u\not\eqP v$, then $\Phi_{u,v}$ is not unifiable.
\end{lemma}

\begin{proof}
Consider the frame $\langle M^*,R^*\rangle$ of \zcref{def:altered}.

We first check where the formulas $\beta_j$ and $\mu_j$ are true. Every $w\in M^*\setminus\{z_0,\ldots,z_m\}$ either is $h$ or reaches $h$, and $h$ and any element of $M$ form a cycle of length two. Hence arbitrarily long paths start at $w$, so $w$ satisfies $\D^{m+1}\T$ and no $\beta_j$. The longest path from $z_i$ has $i$ steps, so $z_i$ satisfies $\beta_i$ and, as $i\leq m$, not $\D^{m+1}\T$. So no $z_i$ satisfies any $\mu_j$. Now $h$ sees $z_0$ and $z_m$, every element sees $z_1$ and $z_m$, the world $c(x,a_i)$ sees $z_{i+1}$ and $z_m$, and $\ov{u}$ also sees $z_{k+2}$. These are the only successors that satisfy some $\beta_i$, and $i+1\leq k+1<k+2<m$. Hence $\mu_0$ is true exactly at $h$, $\mu_1$ exactly at the elements of $M$, and $\mu_{i+1}$ exactly at the worlds $c(x,a_i)$. Since every element sees $h$, the formula $\delta$ is true exactly at the elements of $M$. Among the elements, $\D\beta_{k+2}$ is true exactly at $\ov{u}$.

Next we evaluate the boxes. We have $h\models\B(\delta\jt \lambda)$ iff $x\models \lambda$ for every $x\in M$. Let $x\in M$. The only $y$ with $xR^*y$ and $y\models\mu_{i+1}$ is $c(x,a_i)$, and the only $y$ with $c(x,a_i)R^*y$ and $y\models \delta$ is $x\ov{a_i}$. So $x\models[a_i]\lambda$ iff $x\ov{a_i}\models \lambda$, and by induction on $w$, $x\models[w]\lambda$ iff $x\ov{w}\models \lambda$.

Now fix any valuation. We show that $\Gd(p)\et\AM(p)$ is true at $h$ and $D_{u,v}$ is false at $h$.
\begin{enumerate}
\item Let $(r,s)\in P$. Then $\ov{r}=\ov{s}$, so at every element $x$ both $[r]p$ and $[s]p$ have the truth value of $p$ at $x\ov{r}=x\ov{s}$. This makes the first part of $\AM(p)$ true at $h$. For the second part, if $p$ is true at every element of $M$, then it is true at every $x\ov{a}$, so $\B(\delta\jt [a]p)$ is true at $h$.
\item For every $y\in M^*$, $y\models\mu_0$ iff $y=h$. So for every $l$, the formula $\B^l(\mu_0\jt p)$ is true at $h$ if $p$ is, and $\B^l(\mu_0\jt\n p)$ is true at $h$ if $p$ is false there. Hence $\Gd(p)$ is true at $h$.
\item We have $hR^*\ov{\emp}$ and $\ov{\emp}\models \delta$. There $[u]\D\beta_{k+2}$ is true, because $\D\beta_{k+2}$ is true at $\ov{u}$, and $[v]\D\beta_{k+2}$ is false, because $\ov{v}\neq\ov{u}$. So $D_{u,v}$ is false at $h$.
\end{enumerate}
Hence $\Phi_{u,v}$ is false at $h$ under every valuation. Let $\sigma$ be a substitution and $V$ a valuation. By \zcref{fact:subst}, $\sigma(\Phi_{u,v})$ is true at $h$ under $V$ iff $\Phi_{u,v}$ is true at $h$ under $V^\sigma$, which is not the case. So $\sigma(\Phi_{u,v})$ is not valid in this frame, and $\sigma$ is not a unifier.
\end{proof}

We turn to the case $u\eqP v$. By \zcref{fact:steps} there are finitely many steps from $u$ to $v$, and each step will be matched by finitely many instances of $\AM$. For instance, in the nice presentation $abb\eqP ab\eqP a$ by two steps with $ab=a$, and the first parts of $\AM([b]\D\beta_4)$ and $\AM(\D\beta_4)$ contain $\B(\delta\jt([a][b][b]\D\beta_4\leftrightarrow[a][b]\D\beta_4))$ and $\B(\delta\jt([a][b]\D\beta_4\leftrightarrow[a]\D\beta_4))$, which together imply $D_{abb,a}$.

\begin{lemma}[Finitely many instances]\label{lem:instances}
If $u\eqP v$, then there are ground formulas $\theta_1,\ldots,\theta_n$ such that $\VK\bigwedge_{j=1}^n\AM(\theta_j)\jt D_{u,v}$.
\end{lemma}

\begin{proof}
We first show the following claim. If $w'$ is obtained from $w$ by one step, then finitely many ground instances of $\AM$ imply $\B(\delta\jt([w]\D\beta_{k+2}\leftrightarrow[w']\D\beta_{k+2}))$.

Let the step go from $\alpha r\gamma$ to $\alpha s\gamma$, where $(r,s)\in P$. A step from $\alpha s\gamma$ to $\alpha r\gamma$ needs the same equivalence, read backwards. We argue by induction on the length of $\alpha$.
\begin{enumerate}
\item \textbf{The case $\alpha=\emp$.} We use the instance $\AM([\gamma]\D\beta_{k+2})$. Its first part contains $\B(\delta\jt([r][\gamma]\D\beta_{k+2}\leftrightarrow[s][\gamma]\D\beta_{k+2}))$, which is the formula $\B(\delta\jt([r\gamma]\D\beta_{k+2}\leftrightarrow[s\gamma]\D\beta_{k+2}))$ we need.
\item \textbf{The case $\alpha=a\alpha'$.} Let $\lambda:=[\alpha'r\gamma]\D\beta_{k+2}$ and $\lambda':=[\alpha's\gamma]\D\beta_{k+2}$. These are ground formulas, and by the induction hypothesis finitely many instances imply $\B(\delta\jt(\lambda\leftrightarrow \lambda'))$. We add the instance $\AM(\lambda\leftrightarrow \lambda')$. Its second part contains $\B(\delta\jt(\lambda\leftrightarrow \lambda'))\jt\B(\delta\jt[a](\lambda\leftrightarrow \lambda'))$, so we obtain $\B(\delta\jt[a](\lambda\leftrightarrow \lambda'))$. Since $[a]$ is a composition of boxes of the form $\B(\vp\jt\,\cdot\,)$, we have $\VK[a](\lambda\leftrightarrow \lambda')\jt([a]\lambda\leftrightarrow[a]\lambda')$, and hence $\B(\delta\jt[a](\lambda\leftrightarrow \lambda'))$ implies $\B(\delta\jt([a]\lambda\leftrightarrow[a]\lambda'))$. This is the formula $\B(\delta\jt([\alpha r\gamma]\D\beta_{k+2}\leftrightarrow[\alpha s\gamma]\D\beta_{k+2}))$ we need.
\end{enumerate}

Now let $u\eqP v$. By \zcref{fact:steps} there are words $u=w_0,w_1,\ldots,w_t=v$ such that each $w_{i+1}$ is obtained from $w_i$ by one step. By the claim, finitely many instances imply $\B(\delta\jt([w_i]\D\beta_{k+2}\leftrightarrow[w_{i+1}]\D\beta_{k+2}))$ for each $i<t$. Since $\B(\delta\jt(\lambda\leftrightarrow \lambda'))\et\B(\delta\jt(\lambda'\leftrightarrow \lambda''))\jt\B(\delta\jt(\lambda\leftrightarrow \lambda''))$ is a theorem of \K{}, all these instances together imply $\B(\delta\jt([u]\D\beta_{k+2}\leftrightarrow[v]\D\beta_{k+2}))$, which is $D_{u,v}$. If $t=0$, then $u=v$, and $D_{u,u}$ is a theorem of \K{} without any instance.
\end{proof}

It remains to replace finitely many ground formulas $\theta_1,\ldots,\theta_n$ with $\VK\bigwedge_{j=1}^n\AM(\theta_j)\jt D_{u,v}$ by a single formula. We sort the worlds by the first instance that fails. For $1\leq j\leq n$ let $C_j:=\bigwedge_{i<j}\AM(\theta_i)\et\n\AM(\theta_j)$, and let $C_*:=\bigwedge_{j=1}^n\AM(\theta_j)$. These formulas are ground, and every world satisfies exactly one of them. We want a world satisfying $\delta$ to agree with $\theta_j$ whenever all the worlds satisfying $\mu_0$ that it sees satisfy $C_j$. To this end we put
\[
\sigma(p):=(\mu_0\et G)\lor\Bigl(\delta\et\bigvee_{j=1}^n\bigl(\theta_j\et\D(\mu_0\et C_j)\bigr)\Bigr),
\]
where $G$ is a ground formula chosen in \zcref{lem:agreement}. If $y\models\mu_0$, then $y\not\models \delta$, since $\VK \delta\jt\n\mu_0$, and so $y\models\sigma(p)$ iff $y\models G$. If $y\models \delta$ and $z\models C_j$ for every $z$ with $yRz$ and $z\models\mu_0$, then $y\models\sigma(p)$ iff $y\models\theta_j$, since $\VK \delta\jt\D\mu_0$.

A world satisfying $\delta$ may see two worlds satisfying $\mu_0$ that satisfy different formulas $C_j$. We will choose $G$ so that, at any world satisfying $\Gd(\sigma(p))$, this cannot happen at a world satisfying $\delta$ within $d$ steps. For worlds $x,y$ of a Kripke frame let $xHy$ iff $y\models\mu_0$ and $xR^ly$ for some $1\leq l\leq d+1$, and let $xH^2y$ iff $xHz$ and $zHy$ for some $z$.

We choose $G$ by means of a standard notion from graph theory.

\begin{definition}[Quasi-kernels]\label{def:qk}
Let $E$ be a binary relation on a set $W$. A set $G\subseteq W$ is \textbf{independent} iff there are no $x,y\in G$ with $xEy$. A \textbf{quasi-kernel} of $E$ is an independent set $G$ such that every $x\in W\setminus G$ reaches $G$ in one or two $E$-steps, that is, $xEz$ for some $z\in G$, or $xEyEz$ for some $y$ and some $z\in G$.
\end{definition}

For example, if $E$ consists of the edges $xEy$, $yEz$ and $zEx$, then $\{x\}$ is a quasi-kernel, and two steps are needed. Chv\'atal and Lov\'asz showed that every finite directed graph has a quasi-kernel \cite{ChvatalLovasz1974}. Erd\H{o}s and Soukup \cite{ErdosSoukup2009} extended this result to directed graphs of finite chromatic number. They call a quasi-kernel in our sense a quasi-sink. The graphs we need may be infinite, but their points fall into finitely many independent classes, so they have finite chromatic number. Yet the existence of a quasi-kernel \emph{per se} is not enough, since it has to be defined by one ground formula in all Kripke frames. So we give a version of the construction of Erd\H{o}s and Soukup that yields such a formula.

\begin{lemma}[Agreement]\label{lem:agreement}
Let $C_1,\ldots,C_N$ be ground formulas such that every world of every Kripke frame satisfies exactly one of them. Then there is a ground formula $G$ with the following property, in every Kripke frame $\langle W,R\rangle$. Let $x\in W$. If $G$ has the same truth value at $x$ as at every $y$ with $xHy$ or $xH^2y$, then $y\models C_i$ whenever $xHy$ and $x\models C_i$.
\end{lemma}

\begin{proof}
We define a relation $E$, build a ground formula $G$ that defines a quasi-kernel of $E$ in every Kripke frame, and then derive the property. The formula $G$ will depend only on the formulas $C_1,\ldots,C_N$, the fixed ground formula $\mu_0$ and the number $d$, so it is independent of the frame.

Fix a Kripke frame $\langle W,R\rangle$. For $x,y\in W$ let $xEy$ iff $xHy$ and there is no $i$ with $x\models C_i$ and $y\models C_i$. For a formula $\lambda$ let $\langle E\rangle \lambda:=\bigvee_{i=1}^N\bigl(C_i\et\bigvee_{l=1}^{d+1}\D^l(\mu_0\et\n C_i\et \lambda)\bigr)$. If $x\models C_i$, then only the $i$-th disjunct can be true at $x$, and it says that $y\models \lambda$ for some $y$ with $xHy$ and $y\not\models C_i$. So $x\models\langle E\rangle \lambda$ iff $y\models \lambda$ for some $y$ with $xEy$.

We now build $G$ by removing the classes one at a time. Define ground formulas by $Q_0:=\T$, and $S_i:=Q_{i-1}\et C_i$ and $Q_i:=Q_{i-1}\et\n S_i\et\n\langle E\rangle S_i$ for $1\leq i\leq N$. Then, going backwards, let $G_N:=\Bot$, $G_{i-1}:=G_i\lor(S_i\et\n\langle E\rangle G_i)$ and $G:=G_0$. In words, $S_i$ is the part of $Q_{i-1}$ that satisfies $C_i$, and $Q_i$ is what remains of $Q_{i-1}$ after removing $S_i$ and all worlds with an $E$-edge into $S_i$. In the rest of the proof we identify a ground formula with the set of worlds where it is true, and we fix a Kripke frame. We show, by downward induction on $i$, that $G_i$ is an independent subset of $Q_i$ and that every world of $Q_i$ outside $G_i$ reaches $G_i$ in one or two $E$-steps.

For $i=N$ the set $Q_N$ is empty. Indeed, a world of $Q_N$ lies in every $Q_{j-1}$ but in no $S_j$, so it satisfies no $C_j$, and there is no such world. So the claim holds with $G_N=\emptyset$.

Now assume the claim for $i$, where $0<i\leq N$, and let us prove it for $i-1$. Clearly $G_{i-1}\subseteq Q_{i-1}$, since $G_i\subseteq Q_i\subseteq Q_{i-1}$ and $S_i\subseteq Q_{i-1}$. Next, $G_{i-1}$ is independent. The set $G_i$ is independent by assumption. There is no $E$-edge inside $S_i$, since all its worlds satisfy $C_i$. A world of $S_i$ that belongs to $G_{i-1}$ has no $E$-edge into $G_i$, by the definition of $G_{i-1}$. And no world of $G_i$ has an $E$-edge into $S_i$, since $G_i\subseteq Q_i$ and $Q_i$ excludes such worlds. Finally, let $x\in Q_{i-1}$ be outside $G_{i-1}$. There are three cases, and they are exhaustive because $Q_{i-1}$ is the union of $Q_i$, $S_i$ and the remaining worlds.
\begin{enumerate}
\item If $x\in Q_i$, then $x\notin G_i$, and by assumption $x$ reaches $G_i\subseteq G_{i-1}$ in one or two $E$-steps.
\item If $x\in S_i$, then $x\notin G_{i-1}$ means, by the definition of $G_{i-1}$, that $xEy$ for some $y\in G_i$.
\item Otherwise $x$ was removed from $Q_{i-1}$ because $xEy$ for some $y\in S_i$. If $y\in G_{i-1}$, we are done. If not, then by the previous case $yEz$ for some $z\in G_i$, so $x$ reaches $G_{i-1}$ in two $E$-steps.
\end{enumerate}
This completes the induction. For $i=0$ we have $Q_0=W$, so $G$ is a quasi-kernel of $E$.

It remains to prove the property of $G$. Suppose that $G$ has the same truth value at $x$ and at every $y$ with $xHy$ or $xH^2y$, and suppose, for a contradiction, that $xEy$ for some $y$. If $x\in G$, then $y\notin G$ because $G$ is independent, although $xHy$. If $x\notin G$, then $x$ reaches some $z\in G$ in one or two $E$-steps, and since $E\subseteq H$ this gives $xHz$ or $xH^2z$. In both cases $G$ takes different truth values at $x$ and at one of the worlds where it should agree with $x$. So there is no $y$ with $xEy$, that is, $y\models C_i$ whenever $xHy$ and $x\models C_i$.
\end{proof}

It remains to note that $\AM(p)$ depends on the truth of $p$ only at worlds satisfying $\delta$ within $d$ steps.

\begin{definition}[Depth]\label{def:depth}
The \textbf{depth} of an occurrence of a variable in a formula is the number of boxes, diamonds included, in whose scope the occurrence lies.
\end{definition}

In the nice presentation the occurrences of $p$ in $[a][b]p$ and $[b][a]p$ in the first two conjuncts of $\AM(p)$ have depth five, and indeed $d=5$.

\begin{lemma}[Properties of $\AM$]\label{lem:Aprops}
\leavevmode
\begin{enumerate}
\item $\VK \AM(p)\leftrightarrow\AM(\delta\et p)$.
\item Every occurrence of $p$ in $\AM(p)$ has depth at most $d$.
\end{enumerate}
\end{lemma}

\begin{proof}
(i) Fix a Kripke model. If $y\models\psi$ iff $y\models\psi'$ for every $y$ with $y\models \delta$, then $\B(\delta\jt\psi)$ and $\B(\delta\jt\psi')$, and hence also $[a_i]\psi$ and $[a_i]\psi'$, are true at the same worlds. By induction on $w$, $y\models[w]\psi$ iff $y\models[w]\psi'$ for every $y$ with $y\models \delta$. Apply this to $\psi=p$ and $\psi'=\delta\et p$. Then each conjunct of $\AM(p)$ is true at the same worlds as the corresponding conjunct of $\AM(\delta\et p)$, since in both parts the formulas $p$, $[r]p$, $[s]p$ and $[a]p$ are evaluated only at successors satisfying $\delta$.

(ii) In $\B(\delta\jt [r]p)$ the occurrence of $p$ lies under the first box and two boxes for each letter of $r$, so its depth is $2|r|+1\leq 2L+1\leq d$. In $\B(\delta\jt p)$ and $\B(\delta\jt [a]p)$ the depths are $1$ and $3$, and $3\leq d$.
\end{proof}

\begin{fact}[Locality]\label{lem:locality}
Suppose every occurrence of $p$ in $A(p)$ has depth at most $n$, and let $\psi,\psi'$ be formulas with $y\models\psi$ iff $y\models\psi'$ for every $y$ with $xR^ly$ for some $l\leq n$. Then $x\models A(\psi)$ iff $x\models A(\psi')$ \cite{BlackburnDeRijkeVenema2001}.
\end{fact}

\begin{proof}
By induction on $A(p)$, simultaneously for all $n$ and $x$. If $p$ does not occur in $A(p)$, the claim is immediate. The atomic and Boolean cases are immediate. For $A(p)=\B A'(p)$ with $p$ occurring in $A'(p)$, we have $n\geq 1$, and the hypothesis at $x$ implies the corresponding agreement within $n-1$ steps of each successor of $x$. The induction hypothesis for $A'(p)$ at each such successor yields the claim.
\end{proof}

\begin{lemma}[One substitution]\label{lem:compression}
Let $\theta_1,\ldots,\theta_n$ be ground formulas with $\VK\bigwedge_{j=1}^n\AM(\theta_j)\jt D_{u,v}$. Then $\Phi_{u,v}$ has a unifier $\sigma$ with $\sigma(p)$ ground.
\end{lemma}

\begin{proof}
If $n=0$, then $D_{u,v}$ is valid in every Kripke frame by hypothesis, and putting $\sigma(p)=\T$ gives a ground unifier. Suppose $n\geq 1$. Let the formulas $C_1,\ldots,C_n$ and $C_*$ be as above, let $G$ be the formula given by \zcref{lem:agreement} for the $N=n+1$ formulas $C_1,\ldots,C_n,C_*$, and let $\sigma(p)$ be the formula displayed above, with this $G$.

Suppose, for a contradiction, that $x\not\models\sigma(\Phi_{u,v})$ for a world $x$ of some Kripke model. Then $x\models\Gd(\sigma(p))\et\AM(\sigma(p))$ and $x\not\models D_{u,v}$. We show four claims.
\begin{enumerate}
\item \emph{$x\models\mu_0$, and $x\models C_j$ for some $j\leq n$.} The formula $\Gd(\sigma(p))$ begins with $\mu_0$. Moreover $\VK C_*\jt D_{u,v}$ by hypothesis, and $x\not\models D_{u,v}$, so $x\not\models C_*$.
\item \emph{$y\models C_j$ for every $y$ with $xHy$.} Since $y\models\sigma(p)$ iff $y\models G$ whenever $y\models\mu_0$, the formula $\Gd(\sigma(p))$ says that $G$ has the same truth value at $x$ as at every $y$ with $y\models\mu_0$ and $xR^ly$ for some $1\leq l\leq 2d+2$. These include all $y$ with $xHy$ or $xH^2y$, so the claim follows from \zcref{lem:agreement}.
\item \emph{If $y\models \delta$ and $xR^ly$ for some $l\leq d$, then $y\models\sigma(p)$ iff $y\models\theta_j$.} Let $yRz$ and $z\models\mu_0$. Then $xR^{l+1}z$ with $1\leq l+1\leq d+1$, so $xHz$, and $z\models C_j$ by (ii). So the claim follows from the second observation after the definition of $\sigma(p)$.
\item \emph{$x\models\AM(\theta_j)$.} By (iii), $y\models \delta\et\sigma(p)$ iff $y\models \delta\et\theta_j$ for every $y$ with $xR^ly$ for some $l\leq d$, since both are false at $y$ if $y\not\models \delta$. By \zcref{lem:Aprops}(ii) and \zcref{lem:locality}, $x\models\AM(\delta\et\sigma(p))$ iff $x\models\AM(\delta\et\theta_j)$. By \zcref{lem:Aprops}(i) and closure under substitution, $\AM(\sigma(p))$ is equivalent to $\AM(\delta\et\sigma(p))$, and $\AM(\theta_j)$ to $\AM(\delta\et\theta_j)$. Since $x\models\AM(\sigma(p))$, also $x\models\AM(\theta_j)$.
\end{enumerate}
But $x\models C_j$, and $C_j$ contains $\n\AM(\theta_j)$, contradicting (iv). Hence $\sigma(\Phi_{u,v})$ is valid in every Kripke frame, that is, $\VK\sigma(\Phi_{u,v})$.
\end{proof}

\begin{proposition}\label{prop:reduction}
For all words $u,v\in\Sigma^*$, $u\eqP v$ iff $\Phi_{u,v}$ is unifiable.
\end{proposition}

\begin{proof}
($\meta$) Let $u\eqP v$. By \zcref{lem:instances} there are ground formulas $\theta_1,\ldots,\theta_n$ with $\VK\bigwedge_j\AM(\theta_j)\jt D_{u,v}$, and by \zcref{lem:compression} the formula $\Phi_{u,v}$ has a unifier.

($\Rmeta$) This is the contrapositive of \zcref{lem:countermodel}.
\end{proof}

For the nice presentation, for instance, $\Phi_{abb,a}$ is unifiable and $\Phi_{ab,ba}$ is not.

\begin{theorem}\label{thm:main}
The unification problem for \K{} is undecidable, already for formulas in one variable.
\end{theorem}

\begin{proof}
Take a finite presentation with undecidable word problem, which exists by \zcref{thm:markovpost}. The presentation is fixed, and only the words $u$ and $v$ vary. Suppose there were an algorithm deciding unification for formulas in one variable. Given $u$ and $v$ we could compute $\Phi_{u,v}$, which contains no variable other than $p$, test whether it is unifiable, and so decide by \zcref{prop:reduction} whether $u\eqP v$. This contradicts the choice of the presentation. \emph{A fortiori}, unification in \K{} is undecidable.
\end{proof}

\section{Conclusions}

We expect that the method of this note can be generalised to other problems, and we are currently working on this.

\section*{Use of AI}

The proofs were obtained by AI and us in an intensive collaboration with a custom harness. The models took the lead in proposing the solutions, and we were the guiding force. We used various models, ChatGPT (Astra and Sol) and Claude (Fable and Opus). The simplification presented here was obtained in a dialogue with these models, and the Lean formalization was produced in the same way. These models also helped with the language of this note and with some of its phrasings. The accompanying formalization covers the whole proof, including the theorem of Markov and Post, in Lean~4 with Mathlib. The formalization is available at \url{https://github.com/Haptism89/unification_k}, and we will keep developing this repository. Besides the reduction presented here, we have alternative reductions to unification in \K{}, from the halting problem for two-counter machines and from the domino problem, and an approach that builds on Je\v{r}\'abek's analysis of unifiers in \K{} \cite{Jerabek2015}. We also obtained other results in the vicinity of this problem but did not manage to verify them. Anyone interested in cooperating on these problems is encouraged to contact us.

\end{document}